%% file: RobustifyingFramePotential.tex
\documentclass[conference]{IEEEtran}
\IEEEoverridecommandlockouts

\usepackage{cite}
\usepackage{amsmath,amssymb,amsfonts,amsthm}
\usepackage{blkarray}
\usepackage{algorithmic}
\usepackage{graphicx}
\usepackage{booktabs}
\usepackage{textcomp}
\usepackage{xcolor}
\usepackage{hyperref}
\usepackage{cleveref}
\crefname{figure}{Fig.}{Figs.}
\Crefname{figure}{Fig.}{Figs.}
\usepackage[normalem]{ulem}
\usepackage{mathtools}
\def\BibTeX{{\rm B\kern-.05em{\sc i\kern-.025em b}\kern-.08em
    T\kern-.1667em\lower.7ex\hbox{E}\kern-.125emX}}

\newtheorem{lemma}{Lemma}
\newcommand{\FPpen}{\mathrm{FP}_{\mathrm{pen}}}

\begin{document}

\title{Improving Noise Robustness in Frame-Potential-Based Graph Signal Sampling\\
\thanks{Funded by the German Research Council (DFG) within Research Training Group 2236 (UnRAVeL) and by the European Union (ERC, HIGH-HOPeS, 101039827). Views and opinions expressed are however those of the authors only and do not necessarily reflect those of the European Union or the European Research Council Executive Agency. Neither the European Union nor the granting authority can be held responsible for them.
The authors used Claude Code (Claude Opus 5.5) and OpenAI Codex (GPT-5.4, Sol 5.6,
6, and 6.1) to assist in writing and editing the manuscript and the code.
All authors reviewed the final manuscript and take full responsibility for the content.}
}

\author{\IEEEauthorblockN{Jana M.\ Hauer}
\IEEEauthorblockA{
\textit{Depts. of Computer Science \& Biology}\\
\textit{Center for Computational Life Sciences}\\
\textit{RWTH Aachen University, Germany}\\
hauer@netsci.rwth-aachen.de}
\and
\IEEEauthorblockN{Michael T.\ Schaub}
\IEEEauthorblockA{
\textit{Depts. of Computer Science \& Biology}\\
\textit{Center for Computational Life Sciences}\\
\textit{RWTH Aachen University, Germany}\\
schaub@netsci.rwth-aachen.de}
\and
\IEEEauthorblockN{Vincent P.\ Grande}
\IEEEauthorblockA{
\textit{Depts. of Computer Science \& Biology}\\
\textit{Center for Computational Life Sciences}\\
\textit{RWTH Aachen University, Germany}\\
grande@netsci.rwth-aachen.de}
}

\maketitle

\begin{abstract}
Graph signal processing (GSP) extends classical signal-processing tools to data on irregular domains. 
A central problem in GSP is the reconstruction of a bandlimited graph signal based on its values on a small subset of nodes.
The quality of this reconstruction depends critically on which nodes are sampled, and a common strategy for selecting the nodes is to minimize the frame potential (FP) of the sampled rows of the bandlimited graph Fourier basis. This promotes near-orthogonal measurements. 
However, the FP also decreases with row norm, so it is biased toward low-energy measurements, which makes reconstruction more sensitive to noise. 
Normalizing the rows removes this bias, but it also discards row energy, which directly governs reconstruction error under noise.

In this work, we start from the mean-squared reconstruction error under additive noise, and propose two noise-aware sampling strategies that balance measurement orthogonality against measurement energy.
First, a pruning strategy removes low-energy nodes before greedy optimization of the normalized FP (NFP). 
Second, we introduce a penalty-based approach that adjusts node weightings according to the noise level.
Both objectives remain submodular and can therefore be greedily optimized with approximation guarantees.
Across benchmark experiments on synthetic and real-world data, we show how our methods can improve reconstruction accuracy over normalized FP in low- and high-noise regimes.
In addition, we extend the framework to edge sampling for flows on simplicial complexes.
\end{abstract}

\section{Introduction}\label{sec:intro}
A central problem in graph signal processing (GSP) is reconstructing a graph signal from observations at only a subset of its nodes. 
Because reconstruction accuracy depends strongly on the observed nodes, selecting a good sampling set is a key part of this problem. Such settings arise, for example, in sensor networks, where sparse measurements reduce energy and communication costs, and in large-scale systems, where observing every node is infeasible.

In many applications, graph signals are smooth, meaning that neighboring nodes tend to have similar values. Such signals are commonly modeled as bandlimited, i.e., they lie in the span of the first $r$ eigenvectors of the graph Laplacian. 
If we collect these eigenvectors in a matrix $U_r$, then sampling amounts to selecting rows of $U_r$, and we denote by $U_{\mathcal{S},r}$ the submatrix corresponding to the sampling set $\mathcal{S}$.

In the noiseless setting, a bandlimited signal can be perfectly recovered from its samples whenever $U_{\mathcal{S},r}$ has full column rank, i.e., whenever $r$ of the selected rows are linearly independent.
Under measurement noise, however, full rank no longer guarantees accurate reconstruction, and the choice of nodes becomes crucial:
under additive white Gaussian noise, the mean squared error (MSE) of a least-squares reconstruction is proportional to the sum of the inverse eigenvalues of $U_{\mathcal{S},r}^\top U_{\mathcal{S},r}^{}$.
Ideally, we would therefore select $\mathcal{S}$ to minimize this quantity.
However, this is an instance of A-optimal design, which is NP-hard in general~\cite{nikolov2022proportional}. 

Practical methods therefore optimize tractable surrogates of this problem that promote a well-conditioned $U_{\mathcal{S},r}$.
A common surrogate is row orthogonality: selected rows that are nearly orthogonal and of similar norm yield a well-conditioned $U_{\mathcal{S},r}$.

A widely used selection criterion that optimizes row-orthogonality of $U_{\mathcal{S},r}^{}$ is the frame potential (FP)~\cite{ranieri2014sensorplacement,benedetto2003tightframes}. 
The FP has favorable theoretical properties: it provides worst-case bounds on reconstruction error, and a submodular formulation allows greedy selection with a guaranteed approximation ratio \cite{ranieri2014sensorplacement}.
However, in practice, FP tends to favor nodes with low-energy rows (i.e., small row norms), which leads to a poor signal-to-noise ratio (SNR) at the sampled nodes. 
A common remedy is to normalize the rows, yielding a normalized frame potential (NFP)~\cite{ranieri2014sensorplacement}.

We argue, however, that this normalization is still suboptimal, as it ignores the importance of row energy for noise robustness.
This was already noted in the original work by Ranieri et al.~\cite{ranieri2014sensorplacement}, who remarked that removing rows of comparatively small norm could improve their FP-based sampling strategy, but did not investigate this idea further.

To address this shortcoming of FP-based node selection, we propose two methods that explicitly balance the orthogonality and energy of the sampled rows.
Our sampling strategies retain the computational advantages of the frame potential framework, while substantially improving reconstruction performance:
\begin{itemize}
  \item a \emph{pruning} strategy that removes low-energy nodes before greedy NFP optimization, and
  \item a \emph{penalty-based} objective that adds a regularization term to the NFP to account for the energy of each sampled row relative to the noise level.
\end{itemize}
Both objectives remain submodular and can therefore be optimized greedily with the same approximation guarantees. In experiments, our methods improve reconstruction accuracy over the normalized FP in both low- and high-noise regimes.

Code to reproduce the experiments is available at \href{https://gitlab.git.nrw/rwth-netsci/2026-improving-noise-robustness-in-frame-potential-based-graph-signal-sampling/}{gitlab}.

\section{Related Work}
\label{sec:related}

For bandlimited signals, deterministic methods typically select nodes greedily according to a spectral criterion of $U_{\mathcal{S},r}$. Chen et al.~\cite{chen2015discrete} maximize the smallest singular value, while Tsitsvero et al.~\cite{tsitsvero2016signals} compare greedy selection based on the MSE, the log-determinant, and the smallest eigenvalue.
Chamon and Ribeiro~\cite{chamon2017greedy} derive bounds on the approximate supermodularity of the Bayesian reconstruction MSE, yielding performance guarantees for greedy sampling; when the signal and noise statistics are known and the computational budget allows, their greedy algorithm minimizes the Bayesian MSE directly.
To avoid a full eigendecomposition, Anis et al.~\cite{anis2016efficient} use graph spectral proxies.
The frame potential~\cite{ranieri2014sensorplacement}, which we build on, instead targets orthogonality of the selected rows. It is cheaper to evaluate than spectral criteria, and its reduction under node removal is submodular. However, as discussed in Section~\ref{sec:intro}, FP is biased towards low-energy rows.
Closely related to our work, Wang et al.~\cite{wang2018aoptimal} approximate A-optimal sampling via truncated Neumann series, where a quadratic truncation balances FP and row energy; in our Bayesian low-SNR expansion (Section~\ref{sec:bayesian-low-snr}), their relative weight is instead determined by the signal and noise variances.

A complementary line of work uses row energy directly. Puy et al.~\cite{puy2018randomsampling} sample nodes at random with probability proportional to the squared row norms of $U_r$, termed local graph coherence, and show that this reduces the number of samples required for stable recovery. Random schemes, however, provide guarantees only in expectation or with high probability and generally require more than $r$ samples.

Our work lies between these two lines: we retain the deterministic, submodular frame potential framework but explicitly account for row energy.

\section{Preliminaries}
\label{sec:prelim}

Consider a graph with $n$ nodes and a graph signal $x \in \mathbb{R}^n$. As outlined in Section~\ref{sec:intro}, smooth signals are commonly modeled as bandlimited, i.e., they lie in the span of the first $r$ eigenvectors of a graph operator $Q$, such as the graph Laplacian \cite{tanaka2020sampling}.

Let $Q = U \Lambda U^\top$ denote the eigendecomposition of $Q$, with eigenvalues sorted in ascending order. The signal is represented in the graph spectral domain by projecting it onto the eigenbasis, yielding the spectral coefficients $x_f = U^\top x$. For a bandlimited signal, only the $r$ lowest frequencies are present, so that $x_f = U_r^\top x$ where $U_r \in \mathbb{R}^{n \times r}$ contains the first $r$ eigenvectors. Signal reconstruction then follows as $x = U_r x_f$.

Since $U_r \in \mathbb{R}^{n \times r}$ with $n > r$, the system is overdetermined and exact recovery does not require all $n$ rows. This is the key observation that enables signal reconstruction from partial observations. Let $\mathcal{S} \subseteq \{1, \ldots, n\}$ denote the set of sampled nodes and let $U_{\mathcal{S},r} \in \mathbb{R}^{|\mathcal{S}| \times r}$ be the corresponding row-restricted matrix.
In practice, we observe the bandlimited signal $x = U_r x_f$ on $\mathcal{S}$ under noise,
$x_{\mathcal{S}} = U_{\mathcal{S},r}\, x_f + \epsilon$, where we model $\epsilon \sim \mathcal{N}(0, \sigma_e^2 I)$ as white Gaussian noise.
If $U_{\mathcal{S},r}$ has full column rank, the spectral coefficients can be estimated by least squares, $\tilde{x}_f = U_{\mathcal{S},r}^{\dagger}\, x_{\mathcal{S}}$, where $(\cdot)^\dagger$ denotes the Moore--Penrose pseudoinverse, with MSE
\begin{equation}
  \mathrm{MSE}(\tilde{x}_f) = \mathbb{E}\,\|\tilde{x}_f - x_f\|_2^2
  = \sigma_e^2 \sum_{k=1}^{r} \frac{1}{\mu_k},
\end{equation}
where $\mu_k$ are the eigenvalues of $U_{\mathcal{S},r}^\top U_{\mathcal{S},r}$ \cite{ranieri2014sensorplacement}.

Under noise, the least-squares error grows as the smallest singular values of $U_{\mathcal{S},r}$ shrink, which happens when the selected rows are nearly linearly dependent \cite{puy2018randomsampling}. Selecting rows that are close to mutually orthogonal avoids this, and a standard measure of row orthogonality is the frame potential \cite{ranieri2014sensorplacement,benedetto2003tightframes}

\[
\mathrm{FP}(U_{\mathcal{S},r}) = \sum_{i,j \in \mathcal{S}} \langle \psi_i, \psi_j \rangle^2,
\]
where $\psi_i$ is the $i$th row of $U_r$.

The singular values also scale with the row norms, so high-energy rows make the reconstruction more robust to noise. $\mathrm{FP}$, however, favors low-energy rows, since these yield small inner products. To counteract this bias, in practice each row is normalized to unit length, yielding the normalized frame potential~\cite{ranieri2014sensorplacement}

\[\mathrm{FP}_{\mathrm{norm}}(U_{\mathcal{S},r}) =\sum_{i,j\in \mathcal{S}} \frac{\langle \psi_i, \psi_j \rangle^2}{\langle \psi_i, \psi_i \rangle\langle \psi_j, \psi_j \rangle}.\]

A set function $f: 2^{\mathcal{V}} \to \mathbb{R}$ on the node set $\mathcal{V} = \{1, \ldots, n\}$ is submodular if $f(\mathcal{A} \cup \{v\}) - f(\mathcal{A}) \geq f(\mathcal{B} \cup \{v\}) - f(\mathcal{B})$ for all $\mathcal{A} \subseteq \mathcal{B} \subseteq \mathcal{V}$ and $v \in \mathcal{V} \setminus \mathcal{B}$.
For normalized ($f(\emptyset)=0$), monotone, submodular functions, greedy maximization achieves at least a fraction $(1 - 1/e)$ of the optimal value~\cite{nemhauser1978analysis}.
The reduction of FP and of NFP under node removal, viewed as a function of the set of removed nodes, are such functions~\cite{ranieri2014sensorplacement}.
Hence, starting from the full node set, greedily removing the node whose removal yields the smallest (normalized) frame potential comes with a near-optimality guarantee.

\input{theory}
\input{heuristics}

\input{experiments}

\input{conclusion}

\bibliographystyle{IEEEtran}
\bibliography{references}

\end{document}

%% file: theory.tex
\section{Bayesian Optimality in the Low-SNR Regime}
\label{sec:bayesian-low-snr}

In this section, we assume that the signal and noise variances are known (or can be inferred), so that we can compute the Bayesian expected error for any sampling set $\mathcal{S}$.
We derive a low-SNR approximation of this error that contains both the ordinary frame potential and a term depending on the SNR and the row energies of the sampling set.
This motivates adapting the frame potential to explicitly account for noise and row energy, even beyond the low-SNR regime.
Concretely, we assume a Gaussian prior $x_f\sim\mathcal{N}(0,\sigma_\alpha^2 I_r)$ and independent Gaussian observation noise with variance $\sigma_e^2$.
Define $\eta=\sigma_e^2/\sigma_\alpha^2$ and $M_{\mathcal{S}}=U_{\mathcal{S},r}^\top U_{\mathcal{S},r}$.
For a fixed sampling set, the Bayesian estimate minimizes expected squared reconstruction error and is given by~\cite{chamon2017greedy}
\begin{equation}
  \tilde{x}_f^{\mathrm B}
    =(M_{\mathcal{S}}+\eta I_r)^{-1}U_{\mathcal{S},r}^\top x_{\mathcal{S}}.
  \label{eq:bayesian-posterior}
\end{equation}
Since $U_r$ has orthonormal columns, the total expected squared error, divided by $\sigma_\alpha^2$, is
\begin{equation}
  R(\mathcal{S})
    :=\frac{\mathbb{E}\|U_r\tilde{x}_f^{\mathrm B}-x\|_2^2}{\sigma_\alpha^2}
    =\operatorname{tr}\!\left[(I_r+M_{\mathcal{S}}/\eta)^{-1}\right].
  \label{eq:bayesian-risk}
\end{equation}

In the low-SNR regime $\|M_{\mathcal{S}}/\eta\|_2\ll1$, and we use a second-order expansion to obtain
\begin{equation}
  R(\mathcal{S})\approx r-\frac{E_{\mathcal{S}}}{\eta}
    +\frac{\mathrm{FP}(U_{\mathcal{S},r})}{\eta^2},
  \label{eq:low-snr-expansion}
\end{equation}
where $E_{\mathcal{S}}=\sum_{i\in\mathcal{S}}\|\psi_i\|_2^2$ is the retained row energy.
For a fixed sample budget, minimizing this approximation is equivalent to minimizing
\begin{equation}
  J_{\mathrm{low}}(\mathcal{S})
    =\mathrm{FP}(U_{\mathcal{S},r})-\eta E_{\mathcal{S}}.
  \label{eq:low-snr-objective}
\end{equation}
The first-order term rewards measurements with high energy (norm) and the second-order term penalizes redundancy between their directions.
Their relative weight is fixed by the signal and noise variances.
This balance motivates the energy-aware heuristics introduced next, whose performance we evaluate experimentally.

%% file: heuristics.tex
\section{Heuristics}
\label{sec:heuristics}

We propose two methods that explicitly account for both orthogonality and row energy in the sampling set selection.

Both FP and normalized FP reward orthogonality among the selected rows, but neither rewards row energy. A toy example\footnote{For simplicity, the columns of $U_r$ are not orthonormal here but analogous examples exist with orthonormal columns.} shows why this can hurt. Consider three nodes with rows
\[
\psi_a = (0.1,\ 1), \qquad \psi_b = (0,\ 0.1), \qquad \psi_c = (1,\ 0),
\]
and a budget of two measurements. Node $c$ measures the first coefficient directly. For the second, we can either choose $a$, a strong measurement slightly tilted towards $c$, or $b$, which is exactly orthogonal to $c$ but ten times weaker. Both FP and normalized FP prefer the perfectly orthogonal set $\{b,c\}$: FP because the small norm of $\psi_b$ makes all its inner products small, and normalized FP because normalization makes $\psi_b$ look as strong as any other row. Under noise, however, the weak reading at $b$ must be amplified tenfold, and the least-squares error of $\{b,c\}$ is about $50$ times larger than that of $\{a,c\}$, regardless of the noise level.

\textbf{Pruned NFP.} Our first method addresses the energy blindness of the normalized frame potential by simply discarding a fraction $p \in [0,1)$ of the nodes with the lowest row energy $e_i=\|\psi_i\|_2^2$.
Then, we run the greedy normalized frame potential selection on the remaining candidates, biasing selection away from low-energy rows.

\textbf{Penalized NFP.} In the low-noise regime, signal strength is less critical, and orthogonality becomes the dominant factor. In contrast, in the high-noise regime, selecting nodes with substantial signal energy is essential for robust performance.
When the signal and noise variances are known, Section~\ref{sec:bayesian-low-snr} shows how to trade off these two effects.
However, the resulting low-SNR objective~\eqref{eq:low-snr-objective} fared poorly in practice (\Cref{tab:experiment-gains}), and we found it more effective to decouple the two effects: our second method combines the energy-blind NFP, which measures orthogonality only, with a penalty term that discourages the selection of rows with low energy relative to the noise level:
\[
\FPpen(U_{\mathcal{S},r})=\mathrm{FP}_{\mathrm{norm}}(U_{\mathcal{S},r}) + \lambda \sum_{i\in \mathcal{S}}(1-\rho_i)^2,
\]
where $\rho_i = e_i/(e_i+\eta)$ and $\eta=\sigma_e^2/\sigma_\alpha^2=\frac{r}{n}\mathrm{SNR}^{-1}$ is the noise-to-signal ratio from Section~\ref{sec:bayesian-low-snr}. Thus, $\rho_i$ is the fraction of the variance of the measurement at node $i$ that is due to the signal. The regularization parameter $\lambda$ controls the strength of this penalty.

Minimizing $\FPpen(U_{\mathcal{S},r})$ directly over $\mathcal{S}$ does not lead to a submodular maximization problem. We therefore reformulate the selection as a removal problem: starting from the full set of nodes $\mathcal{V}$, we choose which rows to
discard and measure the resulting decrease of the objective. We show that the corresponding set function is normalized, monotone, and submodular. Its submodularity holds for every choice of $\lambda$, and monotonicity requires only $\lambda \ge 0$.

Let $T = \mathcal{V} \setminus \mathcal{S}$ be the set of removed rows. Define the set function
\begin{equation}\label{eq:F}
  F(T) = \FPpen(U_{\mathcal{V},r}) - \FPpen(U_{\mathcal{V} \setminus T,r}), \qquad T \subseteq \mathcal{V} .
\end{equation}
Since $\FPpen(U_{\mathcal{V},r})$ does not depend on $T$, maximizing $F(T)$ is equivalent to
minimizing $\FPpen(U_{\mathcal{V} \setminus T,r})$.

\begin{lemma}
The set function $F$ in \eqref{eq:F} is normalized, monotone, and submodular.
\end{lemma}

\begin{proof}
The set function $F$ is normalized if $F(\emptyset) = 0$, which holds trivially.
To show monotonicity, we pick a set $X \subseteq \mathcal{V}$ and a node
$a \in \mathcal{V} \setminus X$, and compute the increment of $F$ due to $a$ with respect
to $X$, showing that it is always nonnegative. Writing
$w_{ij} = \langle \psi_i,\psi_j\rangle^2/(e_i e_j)$, we have:
\begin{align}
  &F(X \cup \{a\}) - F(X)\notag\\
  &\quad= \smashoperator{\sum_{i,j \in \mathcal{V} \setminus X}} w_{ij}
        - \smashoperator{\sum_{\quad \quad i,j \in \mathcal{V} \setminus (X \cup \{a\})}} w_{ij} + \lambda \Bigl( \smashoperator{\sum_{i \in \mathcal{V} \setminus X}} (1 - \rho_i)^2
          - \smashoperator{\sum_{i \in \mathcal{V} \setminus (X \cup \{a\})}} (1 - \rho_i)^2 \Bigr) \notag \\
  &\quad= 2 \smashoperator{\sum_{j \in \mathcal{V} \setminus X}} w_{ja} - w_{aa} + \lambda (1 - \rho_a)^2 \;\ge\; 0 .
  \label{eq:gain}
\end{align}
To show submodularity, we pick $X \subseteq Y \subseteq \mathcal{V}$ and
$a \in \mathcal{V} \setminus Y$. Applying \eqref{eq:gain} to $X$ and to $Y$, and noting
that ${(\mathcal{V} \setminus X) \setminus (\mathcal{V} \setminus Y)} = Y \setminus X$, we obtain
\begin{align*}
  &F(X \cup \{a\}) - F(X) - \bigl( F(Y \cup \{a\}) - F(Y) \bigr) \\
  &\quad= 2 \smashoperator{\sum_{j \in \mathcal{V} \setminus X}} w_{ja}
        - 2 \smashoperator{\sum_{j \in \mathcal{V} \setminus Y}} w_{ja}
   = 2 \smashoperator{\sum_{j \in Y \setminus X}} w_{ja} \;\ge\; 0 .
\end{align*}
Hence $F$ is submodular.
\end{proof}
Consequently, for a budget of $k$ samples, greedily removing the row with the largest marginal gain until $|T| = n - k$ inherits the classical $(1 - 1/e)$ approximation guarantee for maximizing a normalized, monotone, submodular function.

%% file: experiments.tex
\section{Experiments}
\begin{figure*}[!t]
  \centering
  \includegraphics[width=\textwidth]{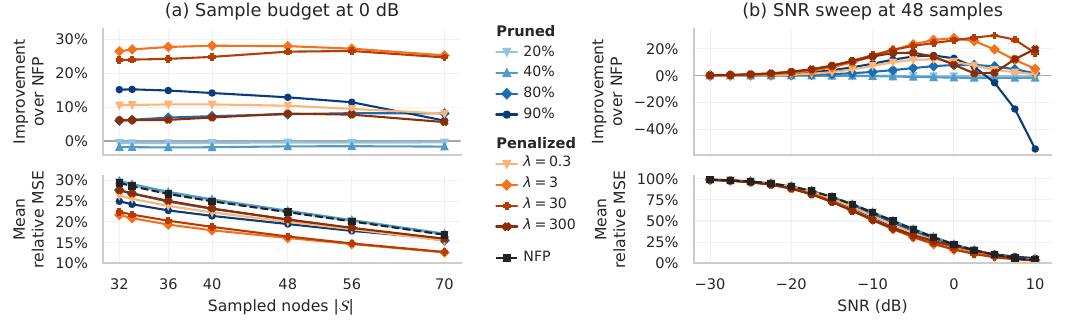}
  \caption{\textbf{Synthetic graphs with known SNR (Bayesian recovery), averaged over all 1500 graphs.} (a)~Varying the sample budget at $0$\,dB. (b)~Varying the SNR at $|\mathcal{S}|=48$. Bottom: mean relative MSE $R=\mathbb{E}[\|\tilde{x}-x\|_2^2/\|x\|_2^2]$. Top: improvement over NFP, $100(1-R/R_{\mathrm{NFP}})$ (positive is better). All penalized variants stay at or above NFP, whereas pruning $90\%$ helps most at low SNR and small budgets but falls far below NFP at high SNR.}
  \label{fig:experiment-sweeps}
\end{figure*}
\begin{table}[!t]
  \caption{Reduction in expected MSE relative to NFP in \% ($\times$: multiple of the NFP error) at $|\mathcal{S}|=48$ and $0$\,dB over 15 graph families. Improved: number of families on which the method has a lower error than NFP. Bold: best value in each column.}
  \label{tab:experiment-gains}
  \centering
  \scriptsize
  \setlength{\tabcolsep}{3pt}
  \renewcommand{\arraystretch}{1.0}
  \begin{tabular}{@{}lrrrr@{}}
    \toprule
    & \multicolumn{2}{c}{Unknown SNR (LS)} & \multicolumn{2}{c}{Known SNR (Bayes)} \\
    \cmidrule(lr){2-3}\cmidrule(l){4-5}
    Method & median & improved & mean & improved \\
    \midrule
    Pruned NFP ($40\%$) & $-3.8$ & 7/15 & $-1.7$ & 4/15 \\
    Pruned NFP ($80\%$) & $+17.5$ & \textbf{11/15} & $+7.9$ & 11/15 \\
    Pruned NFP ($90\%$) & $\mathbf{+38.1}$ & 9/15 & $+12.3$ & 11/15 \\
    \midrule
    Penalized NFP ($\lambda=0.3$) & --- & --- & $+10.5$ & \textbf{15/15} \\
    Penalized NFP ($\lambda=3$) & --- & --- & $\mathbf{+28.1}$ & 13/15 \\
    Penalized NFP ($\lambda=30$) & --- & --- & $+26.1$ & 13/15 \\
    Penalized NFP ($\lambda=300$) & --- & --- & $+6.7$ & 10/15 \\
    \midrule
    FP & $\times113$ & 0/15 & $\times4.0$ & 0/15 \\
    Row-energy random & $\times5.1$ & 0/15 & $\times1.4$ & 0/15 \\
    Low-SNR approx. & --- & --- & $\times3.6$ & 0/15 \\
    \bottomrule
  \end{tabular}
\end{table}

\begin{figure}[!t]
  \centering
  \includegraphics[width=\columnwidth]{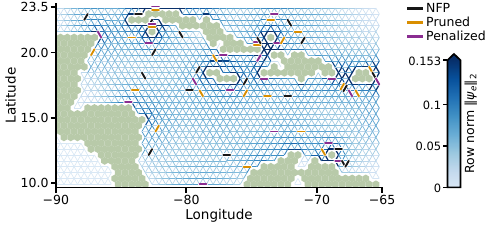}
  \caption{\textbf{Ocean flow sampling.} We use a hexagonal grid of the Caribbean between $10^\circ$ and $23.5^\circ$N and between $90^\circ$ and $65^\circ$W, keeping only cells whose centers lie on water, and average the drifter flows over the years 1992--2020.
  We keep the 16 lowest Hodge modes (7 harmonic, 5 gradient, and 4 curl modes), which capture $39\%$ of the flow energy, and rescale the projected flow to total energy $16$.
  Each method then selects 20 of the 3236 edges at $0$\,dB, and the errors are averaged over the noise.
  The colors show the row norms, and the highlighted edges show the sampling sets of the three methods.
  The relative MSE is $47.6\%$ for NFP, $30.3\%$ for pruned NFP ($80\%$), and $22.2\%$ for penalized NFP ($\lambda=3$).
  The edges selected by penalized NFP have a $1.7\times$ higher mean row norm than those selected by NFP ($0.164$ vs.\ $0.096$, with $0.128$ for pruned NFP), while the normalized frame potential is nearly the same ($27.5$ vs.\ $27.4$).}
  \label{fig:drifter-sampling}
\end{figure}

\label{sec:experiments}
\subsection{Synthetic graphs}
\textbf{Setup.} We use 15 random-graph variants with $n=1000$ nodes, ranging from sparse to dense (Erd\H{o}s--R\'enyi, Barab\'asi--Albert, Watts--Strogatz, random regular, and stochastic block models), with 100 realizations each.
The signals are spanned by the $r=32$ lowest Laplacian eigenvectors with standard Gaussian coefficients.
By SNR, we denote the average signal power per node divided by the noise variance, and the errors are exact expectations over signal and noise.
We consider two scenarios:
If the SNR is \emph{known}, we use the optimal Bayesian estimator~\eqref{eq:bayesian-posterior} and report the mean error.
If it is \emph{unknown}, only least squares and the SNR-free samplers (FP, NFP, pruning) apply. Since nearly singular sampling sets cause large least-squares outliers, we report the median in this case.

\textbf{Results.} \Cref{tab:experiment-gains} compares the methods at $|\mathcal{S}|=48$ and $0$\,dB.
With known SNR, penalization lowers the error by up to $28\%$, and with $\lambda=0.3$ it outperforms NFP on all 15 graph families.
Pruning $80\%$ of the nodes lowers the error by $18\%$ with unknown SNR and by $8\%$ with known SNR, outperforming NFP on 11 of the 15 families in both cases.
It is worse than NFP on the remaining four (ER with $p\le 0.01$, Watts--Strogatz with $k=4$, and the four-block SBM), where penalization still gains $12$--$51\%$.
Pruning $90\%$ has an even larger median gain ($38\%$ with unknown SNR) but outperforms NFP on only 9 families.
With unknown SNR, however, pruning has poor mean errors due to nearly singular sampling sets on some graphs.
Higher pruning levels are thus more sensitive to the graph class and less preferable in practice, while mild pruning ($\le 40\%$) changes little.
The baselines FP, energy-weighted random sampling, and the low-SNR objective are far worse than NFP.

\Cref{fig:experiment-sweeps} matches the intuition of Section~\ref{sec:heuristics}.
At very low SNR, the samples are mostly noise, every method returns roughly the prior, and the sampling set hardly matters.
At intermediate SNR, energy matters and both methods gain most.
At high SNR, orthogonality dominates. Since $1-\rho_i=\eta/(e_i+\eta)$ shrinks as the noise level decreases, the penalty weakens and penalized NFP approaches NFP, whereas pruning ignores the SNR: pruning $90\%$, the best level at low SNR, raises the error by $55\%$ at $10$\,dB.
The best $\lambda$ depends on the SNR ($\lambda=3$ near $0$\,dB, larger at both extremes).

\subsection{Edge flows on ocean drifter data}
Since our methods only depend on the rows of $U_r$, they are not restricted to signals on nodes and extend directly to flows on the edges of a simplicial complex: instead of the graph Laplacian, we take $U_r$ from the Hodge Laplacian $L_1=B_1^\top B_1+B_2B_2^\top$, where $B_1$ and $B_2$ are the node--edge and edge--triangle incidence matrices~\cite{barbarossa2020topological}, and then sample edges instead of nodes.
We apply this to ocean-drifter data from NOAA~\cite{lumpkin2019gdp}, which we aggregate into flows on a hexagonal grid of the Caribbean~\cite{roddenberry2023productspaces}.
We use the settings that performed well in the synthetic experiments, namely pruning $80\%$ of the edges and a penalty weight of $\lambda=3$.
With these settings, penalized NFP reduces the error of NFP by more than half, and pruning reduces it by over a third.

\Cref{fig:drifter-sampling} shows where this improvement comes from.
The row norms are largest near islands and in narrow channels, and much smaller in the open ocean.
This is plausible, since seven of the 16 retained modes are harmonic, i.e., flows that circulate around the islands enclosed by the grid.
NFP places many of its samples in the open ocean, where the row norms are small, whereas penalized NFP favors the high-energy edges close to the coast.
At the same time, its normalized frame potential is almost the same as that of NFP, so the penalized method gains energy at hardly any cost in orthogonality.

%% file: conclusion.tex
\section{Conclusion}
\label{sec:conclusion}
We studied sampling-based reconstruction of bandlimited graph signals under noise, where existing methods based on (normalized) frame potential primarily focus on orthogonality while neglecting row energy. We showed that this limitation can significantly impact reconstruction quality in practical settings.

We proposed two remedies: pruning low-energy nodes before greedy NFP optimization, and an SNR-aware penalty on row energy that adapts the NFP to the noise level while still enabling greedy optimization. Across experiments, both approaches typically improve reconstruction over the NFP baseline. When the signal and noise statistics are known and runtime is not a constraint, direct greedy minimization of the Bayesian MSE~\cite{chamon2017greedy} is a strong alternative, whereas our modifications offer a simple way to make frame-potential-based sampling more robust to noise. Together, these results highlight the importance of jointly considering orthogonality and signal energy in graph sampling.